\documentclass[11pt]{article}

\usepackage[utf8]{inputenc}
\usepackage[T1]{fontenc}
\usepackage{lmodern}
\usepackage[margin=2.5cm]{geometry}
\usepackage{amsmath,amssymb,bm}
\usepackage{graphicx}
\usepackage{booktabs}
\usepackage{multirow}
\usepackage{array}
\usepackage{caption}
\usepackage[authoryear,round]{natbib}
\usepackage{setspace}
\usepackage{placeins}
\usepackage[hidelinks]{hyperref}

\graphicspath{{figures/}}
\newcommand{\bz}{\mathbf{z}}
\newcommand{\bx}{\mathbf{x}}
\newcommand{\bphi}{\boldsymbol{\phi}}
\newcommand{\bbeta}{\boldsymbol{\beta}}
\newcommand{\E}{\mathrm{E}}
\newcommand{\NB}{\mathrm{NB}}

\title{\textbf{Morphology-Guided Conditional Autoregressive Negative Binomial Models for Predicting Spatial Gene Expression from Histology}}

\author{\textbf{Amin Abed}\\[4pt]
\small Department of Community Health and Epidemiology, Faculty of Medicine\\
\small Dalhousie University, Canada\\[2pt]
\small \href{mailto:Amin.Abed@Dal.ca}{Amin.Abed@Dal.ca}}

\date{}

\begin{document}
\maketitle

%% ============================================================================
\begin{abstract}
\noindent
Spatial transcriptomics measures gene expression at many locations in a tissue section, while routine haematoxylin and eosin (H\&E) images show the tissue structure at the same locations. Most methods that predict expression from histology treat spots as independent regression units, model transformed expression rather than counts, and give no measure of predictive uncertainty. We propose a morphology-guided conditional autoregressive negative binomial model (MG-CAR-NB) for within-section prediction of spot-level counts. Counts follow a negative binomial distribution with a library-size offset and image covariates, and a spatial random effect follows a proper conditional autoregressive (CAR) prior. The weights of the neighbourhood graph decay with the distance between image embeddings of neighbouring spots, at a rate set by a single morphology parameter, so that spatial smoothing is reduced across visible tissue borders. When this parameter is zero, the model reduces to the usual distance-only CAR model, which is therefore nested within MG-CAR-NB. The precision matrix is rescaled for every value of the morphology parameter so that the variance parameter keeps the same meaning. Hyperparameters are estimated by maximising a Laplace approximation to the marginal likelihood, and predictions at held-out spots are scored by the log predictive density, correlation, error and randomised probability integral transform. In a simulation study, morphology weighting reduced prediction error at tissue boundaries by up to 13.5\% when image features carried information on tissue compartments, and it had almost no cost when they did not. In 22 Visium sections of prostate cancer from HEST-1k, with foundation model embeddings as image features, the spatial models raised the mean held-out Pearson correlation from at most 0.59 for image-only models to 0.71, with calibrated predictive distributions. Morphology weighting gave a small further gain that was consistent across sections when neighbouring spots were measured (better on 18 of 22 sections), and the estimated weight was largest for smooth muscle and stromal genes. The gain was less consistent when whole tissue regions were held out.
\end{abstract}


%% ============================================================================
\section{Introduction}\label{sec:intro}

Spatially resolved transcriptomics measures gene expression at known locations in a tissue section \citep{stahl2016}. On the 10x Genomics Visium platform, expression is recorded at spots about 55~\textmu m across, placed on a hexagonal grid with a centre to centre distance of 100~\textmu m, and each spot is matched to the haematoxylin and eosin (H\&E) image of the same section. These data have changed how tissue architecture is studied \citep{rao2021,moses2022}. The H\&E image is cheap and routine, whereas the expression measurement is costly, and parts of a section may fail quality control or may not be profiled. We therefore ask how well expression at a spot can be predicted from the image together with the expression measured at other spots of the same section.

A large body of work predicts expression from histology. \citet{schmauch2020} showed that bulk RNA sequencing profiles of tumours can be predicted in part from whole slide images, and \citet{fu2020} linked image features to genomic and transcriptomic changes across many cancer types. At spot level, ST-Net \citep{he2020} trained a convolutional network on image patches to predict the expression of each spot in breast cancer sections. HisToGene \citep{pang2021} replaced the convolutional network with a vision transformer, and Hist2ST \citep{zeng2022} combined a transformer with a graph neural network so that information from nearby spots is used. BLEEP \citep{xie2023} learned a joint embedding of image patches and expression profiles by contrastive learning and predicted expression by retrieving similar reference spots. A second group of methods uses measured expression together with the image. XFuse \citep{bergenstrahle2022} is a deep generative model with a count likelihood that combines the image and the measured spots to infer expression at higher resolution, and TESLA \citep{hu2023} and iStar \citep{zhang2024} also produce super-resolution expression maps guided by histology. The image features themselves have improved with pathology foundation models. Phikon is a vision transformer \citep{dosovitskiy2021} trained by masked image modelling on more than 40 million histology tiles \citep{filiot2023}, UNI is a larger model trained on a broad collection of tissue types \citep{chen2024}, and the HEST-1k resource collects paired spatial transcriptomics and histology for many organs, with ridge regression on such embeddings as a standard baseline \citep{jaume2024}. Most of these methods regress a transformed expression value, such as log normalised counts, on image features. They give point predictions without a calibrated predictive distribution for the counts, and when they use spatial information, they do so through learned network layers whose behaviour is hard to interpret. The super-resolution methods target resolution within measured areas rather than prediction at unmeasured spots with calibrated uncertainty.

Statistical models for spatial data take a different approach. Spot counts are overdispersed, and the negative binomial distribution is a standard model for them \citep{hafemeister2019}. Spatial models have been used to find genes with spatial patterns, with Gaussian processes in SpatialDE \citep{svensson2018} and count models with spatial kernels in SPARK \citep{sun2020}, and BayesSpace \citep{zhao2021} uses a Markov random field prior on cluster labels to find spatial domains. SpaGCN \citep{hu2021} builds a graph whose edge weights combine physical distance and histology colour and uses it in a graph convolutional network to find spatial domains. Like our approach, it brings image similarity into the graph, but it is a clustering method and has no explicit likelihood for predicting counts. Gaussian Markov random fields, and conditional autoregressive (CAR) models in particular, describe spatial dependence through a sparse precision matrix built from a neighbourhood graph \citep{besag1974,rue2005}. The intrinsic CAR model and its combination with unstructured effects \citep{besag1991}, and the model of \citet{leroux2000}, are widely used in disease mapping and fit naturally with count likelihoods. Because the intrinsic CAR precision is singular and its scale depends on the graph, \citet{sorbye2014} proposed scaling it so that the geometric mean of the marginal variances equals one. This makes the precision parameter interpretable and comparable across graphs, which is essential when the graph itself depends on a parameter, and penalised complexity priors build on this scaling \citep{simpson2017}. Inference for such latent Gaussian models is commonly based on Laplace approximations \citep{tierney1986,rue2009}.

In a CAR model the neighbourhood weights decide where smoothing happens. With equal weights, the prior smooths across every edge of the graph, including edges that cross the border between two different tissue types, where expression may change sharply. The choice of weights is known to affect CAR estimates \citep{earnest2007}. \citet{lee2012} let the weights depend on dissimilarity between neighbouring areas through unknown parameters, so that weights can drop to zero where neighbours differ, which identifies boundaries in disease risk, and \citet{lee2013} treated the weights as unknown quantities to be estimated, which gives locally adaptive smoothing. In tissue, a border between compartments, such as epithelium and stroma, is usually visible in the H\&E image. This suggests that the similarity of the histology between neighbouring spots should set the weights of the graph. To our knowledge, no existing method for spatial transcriptomics combines a count likelihood, an explicit Gaussian Markov random field whose edge weights are learned from histology, a nested comparison with the distance-only model, and calibrated predictive distributions at unmeasured spots.

In this paper we develop this idea into a full predictive model, which we call the morphology-guided conditional autoregressive negative binomial model (MG-CAR-NB). Counts follow a negative binomial distribution with a library-size offset and image covariates, and a proper CAR random effect has edge weights that decay with the distance between image embeddings of neighbouring spots. A single parameter $\lambda$ controls how strongly morphology shapes the graph, and $\lambda=0$ gives the distance-only model, which is therefore nested within MG-CAR-NB. Unlike the dissimilarity models of \citet{lee2012,lee2013}, the dissimilarity comes from high-dimensional image embeddings, the weights are continuous, and the aim is calibrated prediction at held-out spots. We rescale the CAR precision for each value of $\lambda$ \citep{sorbye2014}, so that the variance parameter has the same meaning across graphs, and we estimate all hyperparameters by a Laplace approximation to the marginal likelihood. Predictions are assessed with proper scoring rules and the randomised probability integral transform for counts \citep{gneiting2007,czado2009}, separately at boundary and interior spots. We study the method in a simulation that varies how much the image features know about tissue compartments, and in 22 Visium sections of prostate cancer from HEST-1k \citep{erickson2022,jaume2024}, with embeddings from a pathology foundation model as image features.

We consider within-section prediction, in which expression is measured at some spots of a section and predicted at the others. This setting covers spots lost to quality control and regions that were not profiled, and it shows how much the image adds to expression prediction once spatial dependence is taken into account. Prediction for a section with no measured spots is a different problem that we do not address here. The rest of the paper is organised as follows. Section~\ref{sec:methods} describes the model, inference, prediction and evaluation. Section~\ref{sec:sim} reports the simulation study, and Section~\ref{sec:real} the analysis of the prostate cancer sections. Section~\ref{sec:disc} discusses the results, limitations and possible extensions.

%% ============================================================================
\section{Methods}\label{sec:methods}

Consider one tissue section with $N$ spots. For spot $i$, let $y_{ig}$ be the count of gene $g$, $L_i$ the library size (total count of the spot) and $\bz_i\in\mathbb{R}^K$ a vector of image features computed from the H\&E patch centred on the spot. Let $i\sim j$ denote that spots $i$ and $j$ are neighbours. For Visium data we use the six neighbours of the hexagonal grid, defined by the array row and column indices. Spots are split into a training set $\mathcal{T}$, with observed counts, and a test set $\mathcal{H}$, whose counts are predicted. Each gene is modelled separately, and the gene index is dropped where this causes no confusion.

\subsection{The MG-CAR-NB model}

The counts are modelled as
\begin{align}
y_i \mid \mu_i &\sim \NB(\mu_i,\theta), \qquad \E(y_i\mid\mu_i)=\mu_i,\quad \mathrm{Var}(y_i\mid\mu_i)=\mu_i+\mu_i^2/\theta, \label{eq:nb}\\
\log \mu_i &= \log L_i + \bx_i^\top\bbeta + \phi_i, \label{eq:eta}
\end{align}
where $\bx_i=(1,\bz_i^\top)^\top$, $\bbeta$ is a vector of regression coefficients with prior $\bbeta\sim N(\mathbf{0},100\,\mathbf{I})$, and $\bphi=(\phi_1,\dots,\phi_N)^\top$ is a spatial random effect defined on all $N$ spots, both training and test. The random effect follows a proper CAR prior,
\begin{equation}
\bphi \sim N\!\left(\mathbf{0},\,(\tau\, c_\lambda\, \mathbf{Q}_\lambda)^{-1}\right), \qquad
\mathbf{Q}_\lambda=\mathbf{D}_w-\mathbf{W}_\lambda+\kappa\mathbf{I}, \label{eq:car}
\end{equation}
where $\mathbf{W}_\lambda$ has entries $w_{ij}$ for $i\sim j$ and zero otherwise, $\mathbf{D}_w$ is diagonal with entries $\sum_j w_{ij}$, and $\kappa=0.01$ is a small constant that makes the precision matrix positive definite. The full conditional distribution of $\phi_i$ has mean $\sum_{j\sim i} w_{ij}\phi_j/(\sum_{j\sim i}w_{ij}+\kappa)$, so the weights decide how strongly each neighbour pulls $\phi_i$ towards its own value.

\subsection{Morphology-weighted graph}

The edge weights of the neighbourhood graph in~\eqref{eq:car} are
\begin{equation}
w_{ij}=\exp\!\left(-\lambda\,\frac{\|\bz_i-\bz_j\|^2}{s_z^2}\right), \qquad i\sim j, \label{eq:w}
\end{equation}
where $s_z^2$ is the median of $\|\bz_i-\bz_j\|^2$ over edges between training spots and $\lambda\ge 0$ is estimated. With $\lambda=0$ all weights equal one and the model reduces to a distance-only CAR model, which we call Dist-CAR-NB. As $\lambda$ grows, edges between spots that look different receive small weights, so the random effect can change sharply across a visible border while it stays smooth within regions of similar appearance. Because $\|\bz_i-\bz_j\|^2$ is divided by its median, $\lambda$ is easy to read; with $\lambda=1$, an edge of typical image distance gets weight $e^{-1}\approx0.37$. The same image features enter the mean through $\bx_i$ and the graph through~\eqref{eq:w}, but in different roles. The covariates explain the level of expression from the image, and the weights decide where the residual spatial effect may change.

\subsection{Scaling of the precision matrix}

The marginal variances implied by $\mathbf{Q}_\lambda^{-1}$ depend on the graph and therefore on $\lambda$. Without correction, $\tau$ and $\lambda$ would be confounded, because a change in $\lambda$ also changes the overall scale of the field. Following \citet{sorbye2014}, we set $c_\lambda$ to the geometric mean of the diagonal of $\mathbf{Q}_\lambda^{-1}$,
\begin{equation}
c_\lambda=\exp\!\left\{\frac{1}{N}\sum_{i=1}^N \log\big[(\mathbf{Q}_\lambda^{-1})_{ii}\big]\right\},
\end{equation}
so that the geometric mean of the marginal variances of $\bphi$ equals $1/\tau$ for every $\lambda$. In the simulation study the diagonal of $\mathbf{Q}_\lambda^{-1}$ is computed exactly. For the real sections, with up to about 4{,}000 spots, it is estimated by the Monte Carlo average
\begin{equation}\label{eq:probe}
\widehat{(\mathbf{Q}_\lambda^{-1})}_{ii}=\frac{1}{R}\sum_{r=1}^R (\mathbf{C}_\lambda^{-\top}\mathbf{v}_r)_i^2,
\end{equation}
where $\mathbf{C}_\lambda$ is the lower triangular sparse Cholesky factor of $\mathbf{Q}_\lambda=\mathbf{C}_\lambda\mathbf{C}_\lambda^\top$ and $\mathbf{v}_1,\dots,\mathbf{v}_R$ are $R=32$ standard normal probe vectors, since $\mathbf{C}_\lambda^{-\top}\mathbf{v}_r$ has covariance matrix $\mathbf{Q}_\lambda^{-1}$ \citep{bekas2007}. The probes are drawn once and kept fixed for all values of $\lambda$, so that the objective function stays smooth in $\lambda$.

\subsection{Inference}

Let $\mathbf{u}=(\bbeta^\top,\bphi^\top)^\top$ be the latent vector and $\psi=(\tau,\theta,\lambda)$ the hyperparameters. Only training spots enter the likelihood, while test spots enter through the prior on $\bphi$. For fixed $\psi$, the posterior mode $\hat{\mathbf{u}}$ is found by Fisher scoring with a step-halving line search. Write $\mathbf{P}=\mathrm{blockdiag}(\mathbf{I}/100,\ \tau c_\lambda\mathbf{Q}_\lambda)$ for the prior precision, $\mathbf{J}$ for the design matrix that maps $\mathbf{u}$ to the linear predictors of the training spots, and $\mathbf{H}=\mathbf{J}^\top\mathbf{V}\mathbf{J}+\mathbf{P}$, with $\mathbf{V}$ diagonal with entries $\mu_i\theta/(\theta+\mu_i)$, the negative binomial expected information for the log mean. The log marginal likelihood is approximated by
\begin{equation}
\log p(\mathbf{y}_{\mathcal{T}}\mid\psi)\approx \sum_{i\in\mathcal{T}}\log p(y_i\mid\hat{\mathbf{u}},\theta)-\tfrac12\hat{\mathbf{u}}^\top\mathbf{P}\hat{\mathbf{u}}+\tfrac12\log|\mathbf{P}|-\tfrac12\log|\mathbf{H}|, \label{eq:laplace}
\end{equation}
which is a Laplace approximation \citep{tierney1986,rue2009}. All matrices are sparse, and the determinants and solves use sparse Cholesky factorisations.

The hyperparameters are estimated by maximising~\eqref{eq:laplace} over $(\log\tau,\log\theta,\log\lambda)$ with the simplex algorithm of \citet{nelder1965}. For Dist-CAR-NB, $\lambda$ is fixed at zero. MG-CAR-NB is started from the Dist-CAR-NB estimates of $\tau$ and $\theta$, with $\lambda=0.01$. Because Dist-CAR-NB is nested within MG-CAR-NB, the maximised marginal likelihood of MG-CAR-NB cannot be lower; if the search ends at a lower value, it has failed to converge and the Dist-CAR-NB solution is kept with $\hat\lambda=0$. In the simulation study, the search for MG-CAR-NB started at $\lambda=0.5$ with default values of $\tau$ and $\theta$, without this safeguard. In the real data, the dispersion was bounded by $\theta\le 1000$, at which point the negative binomial is close to the Poisson distribution.

To test whether morphology weighting is needed, we compare MG-CAR-NB with Dist-CAR-NB by the likelihood ratio statistic
\begin{equation}\label{eq:lr}
\mathrm{LR}=2\{\log p(\mathbf{y}_{\mathcal{T}}\mid\hat\psi)-\log p(\mathbf{y}_{\mathcal{T}}\mid\hat\psi_0)\},
\end{equation}
where $\hat\psi_0$ is the estimate under $\lambda=0$. Since $\lambda=0$ lies on the boundary of the parameter space, the reference distribution of LR under the null hypothesis is the mixture $\frac12\chi^2_0+\frac12\chi^2_1$, with a 5\% critical value of 2.71 \citep{self1987}. We check this reference distribution by a parametric bootstrap in Section~\ref{sec:sim}.

\subsection{Prediction}

Predictions at test spots use the Gaussian approximation $\mathbf{u}\mid\mathbf{y}_{\mathcal{T}}\approx N(\hat{\mathbf{u}},\mathbf{H}^{-1})$ at the estimated hyperparameters. Since $\bphi$ is defined on all spots, the approximate posterior of $\phi_i$ for a test spot $i$ combines the CAR conditional on its measured neighbours with the information carried through the graph. We draw $M=300$ samples $\mathbf{u}^{(m)}$ and form the predictive distribution
\begin{equation}
p(y_i^\ast\mid\mathbf{y}_{\mathcal{T}})\approx\frac1M\sum_{m=1}^M \NB\!\left(y_i^\ast;\ \mu_i^{(m)},\hat\theta\right),\qquad \mu_i^{(m)}=L_i\exp(\bx_i^\top\bbeta^{(m)}+\phi_i^{(m)}). \label{eq:pred}
\end{equation}
The point prediction on the normalised scale is $\log(1+10^4\exp(\bx_i^\top\hat\bbeta+\hat\phi_i))$, which corresponds to log transformed counts per 10{,}000 (CP10k).

\subsection{Comparison models}

We compare MG-CAR-NB with three models fitted to the same training spots and the same image features. The first, NB-GLM, is the negative binomial generalised linear model~\eqref{eq:nb} and~\eqref{eq:eta} without $\bphi$, so that prediction uses the image alone; its predictive distributions are formed as in~\eqref{eq:pred}, with draws of $\bbeta$ from its approximate posterior. In the simulation study it was fitted by maximum likelihood. The second, Dist-CAR-NB, is model~\eqref{eq:nb} to~\eqref{eq:car} with $\lambda=0$. The third is ridge regression of $\log(1+\mathrm{CP10k})$ on the same image features, with the penalty chosen by generalised cross validation. This follows the baseline of the HEST benchmark \citep{jaume2024}, gives point predictions only and is used only for the real data.
In the simulation study we also fit two variants of MG-CAR-NB: MG-CAR-NB-PC, with a penalised complexity (PC) prior on $\tau$ such that the probability that the marginal standard deviation of $\phi_i$ exceeds one is 0.01 \citep{simpson2017}, and MG-CAR-NB-joint, in which one value of $\lambda$ is shared by all genes and chosen on the grid $\{0,0.25,0.5,1,2\}$ by the summed profile marginal likelihood.

\subsection{Evaluation}

All scores are computed at test spots. The main criterion is the log predictive density
\begin{equation}\label{eq:lpd}
\mathrm{lpd}=|\mathcal{H}|^{-1}\sum_{i\in\mathcal{H}}\log p(y_i\mid\mathbf{y}_{\mathcal{T}}),
\end{equation}
measured in nats per spot; it is a strictly proper scoring rule \citep{gneiting2007}, and higher is better. We also report the Pearson correlation and the root mean squared error (RMSE) between predicted and observed $\log(1+\mathrm{CP10k})$ in the real data, and the RMSE between predicted and true log rates in the simulation. Calibration is assessed with the randomised probability integral transform \citep{czado2009},
\begin{equation}\label{eq:pit}
u_i=F_i(y_i-1)+\xi_i\,p_i(y_i),
\end{equation}
with $\xi_i\sim U(0,1)$, where $F_i$ and $p_i$ are the predictive distribution and probability mass functions. Under a calibrated model the $u_i$ are uniform, so their histogram is flat at height one and the share of $u_i$ in $(0.05,0.95)$, reported as PIT 90 in the tables, should be close to 0.90. We also report the width of the central 90\% predictive interval in counts. Plain interval coverage is not used because it is inflated by the discreteness of counts.

Scores are reported for all test spots and separately for boundary and interior spots. In the simulation, a boundary spot is a spot with at least one neighbour in the other true compartment. In the real data, the true compartments are unknown. We therefore clustered the image features into three groups by $k$-means \citep{macqueen1967}, smoothed the labels by three passes of majority vote over graph neighbours, and called a spot a boundary spot if at least two of its neighbours belonged to another cluster. These clusters are used only for evaluation and play no role in fitting.

%% ============================================================================
\FloatBarrier
\section{Simulation study}\label{sec:sim}

\subsection{Design}

Each replicate consisted of three sections, each a hexagonal grid of $22\times22$ spots, giving 1{,}452 spots. Each section contained one irregular compartment, such as a tumour region, whose border was a star-shaped curve with a random centre and orientation. Six image features were generated for each spot. Three carried the compartment with strength $s$, as $s\cdot\mathbb{1}(\text{compartment})$ plus a smooth random field (standard deviation 0.3) and independent noise (standard deviation 0.6). The other three were smooth nuisance fields (standard deviation 0.7) plus noise (standard deviation 0.5). All features were standardised. Smooth fields were drawn by random Fourier features that approximate a Gaussian process with squared exponential covariance. The feature strength took the values $s\in\{0,0.75,1.5\}$; with $s=0$ the features carry no information about the compartment.

For each of three genes per replicate, the true log rate was
\[
\eta_i = a + \bz_i^\top\bbeta + \delta\,\mathbb{1}(\text{compartment}_i)+f_i,
\]
with $a\sim U(-7.2,-6.2)$, $\beta_k\sim N(0,0.1^2)$, a compartment effect $\delta$ of random sign and size $U(0.8,1.4)$, and a smooth field $f$ drawn separately inside and outside the compartment, with standard deviation 0.5, so that the field is discontinuous at the border. Library sizes were log normal with median 3{,}000 and log scale standard deviation 0.5, and counts were negative binomial with $\theta\sim U(2,8)$. In a null scenario, used with $s=1.5$, there was neither a compartment effect nor a spatial field ($\eta_i=a+\bz_i^\top\bbeta$). In each section, 30\% of spots were held out at random.

The true spatial field is not a CAR field, so the simulation tests the model under misspecification, as is the case for real tissue. The method is implemented in R with the packages \texttt{Matrix} for sparse matrix computation, \texttt{MASS} and \texttt{hdf5r} to read HEST-1k files, and the image embeddings were computed in Python with PyTorch.

\subsection{Results}

\begin{figure}[t]
\centering
\includegraphics[width=\textwidth]{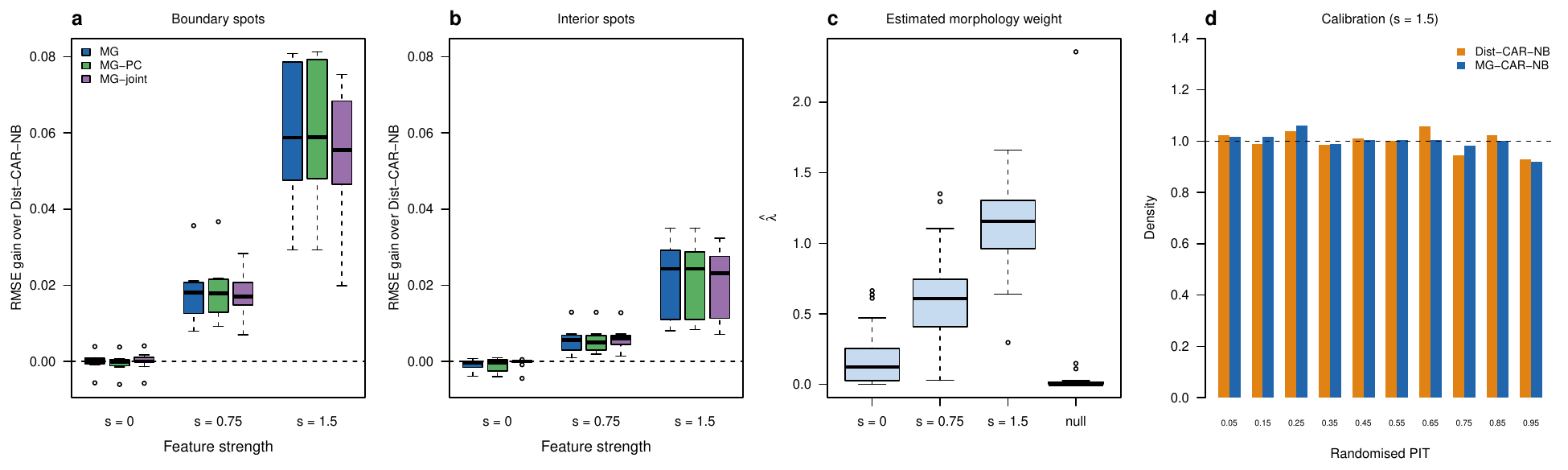}
\caption{Simulation study. (a, b) Reduction in RMSE relative to Dist-CAR-NB at boundary and interior spots. (c) Estimated $\lambda$. (d) Randomised PIT histograms at $s=1.5$.}
\label{fig:sim}
\end{figure}

Table~\ref{tab:sim_acc} gives the accuracy of each model, averaged over the 10 replicates and 3 genes of each setting. Table~\ref{tab:sim_gain} and Figure~\ref{fig:sim}a,b give, for each replicate, the reduction in RMSE relative to Dist-CAR-NB averaged over genes, so that positive values favour the morphology-weighted model; Table~\ref{tab:sim_gain} also gives the share of replicates with a positive reduction. In Figure~\ref{fig:sim}, MG, MG-PC and MG-joint denote MG-CAR-NB with a gene-specific $\lambda$, with the PC prior on $\tau$, and with a shared $\lambda$. Most of the improvement over the image-only model came from the spatial random effect, and Dist-CAR-NB reduced the RMSE of NB-GLM by 41\% to 49\% across settings. When the features carried no compartment information ($s=0$), MG-CAR-NB and Dist-CAR-NB gave practically the same accuracy at boundary and interior spots, with differences of 0.001 or less in RMSE (Table~\ref{tab:sim_gain}). When the features were informative, MG-CAR-NB was better than Dist-CAR-NB in every replicate. With $s=0.75$ the boundary RMSE fell by 0.018 (3.4\%) and the interior RMSE by 0.006 (1.9\%). With $s=1.5$ the boundary RMSE fell by 0.059 (13.5\%) and the interior RMSE by 0.022 (7.6\%). As expected, the gain was larger at boundaries, where the distance-only model smooths across the border. The PC prior on $\tau$ and the shared $\lambda$ gave almost the same results as the gene-specific model.

\begin{table}[t]
\centering
\caption{Simulation study: accuracy at held-out spots by feature strength $s$.}
\label{tab:sim_acc}
\small
\begin{tabular}{llrrrrr}
\toprule
$s$ & Model & RMSE & RMSE boundary & RMSE interior & lpd & PIT 90\\
\midrule
\multirow{5}{*}{0}
 & NB-GLM          & 0.698 & 0.771 & 0.677 & $-2.620$ & 0.909\\
 & Dist-CAR-NB     & 0.353 & 0.570 & 0.275 & $-2.420$ & 0.903\\
 & MG-CAR-NB       & 0.354 & 0.570 & 0.276 & $-2.422$ & 0.902\\
 & MG-CAR-NB-PC    & 0.354 & 0.571 & 0.276 & $-2.422$ & 0.902\\
 & MG-CAR-NB-joint & 0.354 & 0.570 & 0.275 & $-2.420$ & 0.904\\
\midrule
\multirow{5}{*}{0.75}
 & NB-GLM          & 0.646 & 0.685 & 0.635 & $-2.597$ & 0.903\\
 & Dist-CAR-NB     & 0.353 & 0.532 & 0.293 & $-2.412$ & 0.906\\
 & MG-CAR-NB       & 0.344 & 0.513 & 0.288 & $-2.408$ & 0.906\\
 & MG-CAR-NB-PC    & 0.344 & 0.513 & 0.288 & $-2.407$ & 0.908\\
 & MG-CAR-NB-joint & 0.344 & 0.514 & 0.287 & $-2.407$ & 0.906\\
\midrule
\multirow{5}{*}{1.5}
 & NB-GLM          & 0.553 & 0.567 & 0.549 & $-2.497$ & 0.903\\
 & Dist-CAR-NB     & 0.328 & 0.436 & 0.295 & $-2.357$ & 0.904\\
 & MG-CAR-NB       & 0.296 & 0.377 & 0.272 & $-2.342$ & 0.906\\
 & MG-CAR-NB-PC    & 0.296 & 0.377 & 0.272 & $-2.343$ & 0.905\\
 & MG-CAR-NB-joint & 0.298 & 0.382 & 0.274 & $-2.343$ & 0.905\\
\bottomrule
\end{tabular}
\end{table}

\begin{table}[t]
\centering
\caption{Simulation study: reduction in RMSE relative to Dist-CAR-NB, with standard errors in parentheses.}
\label{tab:sim_gain}
\small
\begin{tabular}{llrrrr}
\toprule
$s$ & Model & \multicolumn{2}{c}{Boundary spots} & \multicolumn{2}{c}{Interior spots}\\
\cmidrule(lr){3-4}\cmidrule(lr){5-6}
 & & Gain (SE) & Better & Gain (SE) & Better\\
\midrule
0    & MG-CAR-NB       & $-0.0001$ (0.0008) & 50\%  & $-0.0010$ (0.0005) & 30\%\\
     & MG-CAR-NB-PC    & $-0.0004$ (0.0008) & 40\%  & $-0.0009$ (0.0006) & 30\%\\
     & MG-CAR-NB-joint & $0.0000$ (0.0008)  & 30\%  & $-0.0005$ (0.0005) & 20\%\\
0.75 & MG-CAR-NB       & 0.0182 (0.0024) & 100\% & 0.0056 (0.0010) & 100\%\\
     & MG-CAR-NB-PC    & 0.0188 (0.0024) & 100\% & 0.0055 (0.0010) & 100\%\\
     & MG-CAR-NB-joint & 0.0174 (0.0019) & 100\% & 0.0059 (0.0010) & 100\%\\
1.5  & MG-CAR-NB       & 0.0590 (0.0055) & 100\% & 0.0223 (0.0030) & 100\%\\
     & MG-CAR-NB-PC    & 0.0595 (0.0055) & 100\% & 0.0223 (0.0029) & 100\%\\
     & MG-CAR-NB-joint & 0.0546 (0.0051) & 100\% & 0.0210 (0.0027) & 100\%\\
\bottomrule
\end{tabular}
\end{table}

The estimated $\lambda$ followed the information in the features (Figure~\ref{fig:sim}c). Table~\ref{tab:sim_lambda} gives the median and interquartile range (IQR) of $\hat\lambda$ over replicates and genes, and the share of fits in which the likelihood ratio statistic exceeded the critical value of 2.71. The median of $\hat\lambda$ was 0.12 with $s=0$, 0.61 with $s=0.75$ and 1.16 with $s=1.5$, and it was close to zero in the null scenario (median 0.00, upper quartile 0.02). All models were well calibrated. The share of PIT values in $(0.05,0.95)$ lay between 0.90 and 0.91 in every setting, and the PIT histograms of Dist-CAR-NB and MG-CAR-NB at $s=1.5$ were flat (Figure~\ref{fig:sim}d). In the null scenario, where there was no spatial field, the spatial models predicted almost as well as NB-GLM (lpd $-2.209$ against $-2.208$; RMSE 0.063 to 0.066 against 0.058), so the cost of including the random effect when it is not needed was small.

The dispersion parameter was recovered without bias in the null scenario (median ratio of estimated to true $\theta$ between 1.02 and 1.06 for all models). In the main scenario, the CAR models overestimated $\theta$ (median ratio 2.2 to 2.4), whereas NB-GLM underestimated it (median ratio 0.36). The non-spatial model absorbs the unexplained spatial variation into extra dispersion, while the CAR models absorb part of the true overdispersion, and of the discontinuous field, into $\bphi$. The dispersion should therefore be viewed as a nuisance parameter under misspecification.

\begin{table}[t]
\centering
\caption{Simulation study: estimated $\lambda$ for MG-CAR-NB and rejection rate of the likelihood ratio test.}
\label{tab:sim_lambda}
\small
\begin{tabular}{lcrr}
\toprule
Setting & Fits & $\hat\lambda$, median (IQR) & LR $>2.71$\\
\midrule
$s=0$    & 30 & 0.12 (0.03, 0.25) & 23\%\\
$s=0.75$ & 30 & 0.61 (0.42, 0.74) & 77\%\\
$s=1.5$  & 30 & 1.16 (0.96, 1.30) & 97\%\\
Null     & 15 & 0.00 (0.00, 0.02) & 0\%\\
\bottomrule
\end{tabular}
\end{table}

With $s=0$, the likelihood ratio test rejected $\lambda=0$ in 23\% of fits, well above the nominal 5\%. To find out whether this came from a wrong reference distribution or from misspecification, we ran a parametric bootstrap for ten cases. In each case we fitted Dist-CAR-NB, simulated 49 data sets from the fitted model with a CAR field drawn from its prior, and refitted both models. In the eight cases in which $\lambda$ should not matter ($s=0$ and null), the 2.71 cut-off rejected on average 3.6\% of the bootstrap samples, and the median bootstrap 95\% point was 0.91. The mixture reference distribution is therefore valid, or slightly conservative, when the CAR model is correct. The excess rejection at $s=0$ arises because the true field is not a CAR field. The morphology weights then add some flexibility that the marginal likelihood rewards even when it does not improve prediction. For this reason we use predictive scores, not the likelihood ratio test, to judge whether morphology weighting is useful, and we treat $\hat\lambda$ as a descriptive measure.

%% ============================================================================
\FloatBarrier
\section{Application to prostate cancer sections}\label{sec:real}

\subsection{Data}

We used the prostate cancer Visium sections of \citet{erickson2022} as distributed in HEST-1k version 1.3.0 \citep{jaume2024}. HEST-1k provides, for each section, the spot by gene count matrix with spot locations and, for each spot, a $224\times224$ pixel H\&E patch at 0.5~\textmu m per pixel, which covers 112~\textmu m and is centred on the spot. The cohort in HEST-1k contains 23 sections from two patients, 8 from patient 1 (MEND154 and MEND156 to MEND162) and 15 from patient 2 (MEND139 to MEND153).

Spots under the tissue with at least 200 counts were kept. Edges were defined by the hexagonal grid. Detached pieces of tissue with fewer than 20 connected spots were removed, because their random effects are informed only by the small constant $\kappa$. The analysis includes 22 sections with 55{,}699 spots in total (1{,}394 to 4{,}044 per section, median 2{,}517).

Each patch was embedded with Phikon \citep{filiot2023}, a ViT-Base model trained by masked image modelling on histology, using the class token of the last layer (768 dimensions) after ImageNet normalisation. Within each section and hold-out design, a principal component analysis was fitted to the training spots, and the first $K=8$ standardised components were used both as covariates and in the weights~\eqref{eq:w}.

For each section and hold-out design, we selected the 20 genes with the largest variance of $\log(1+\mathrm{CP10k})$ among genes detected in at least 10\% of training spots, excluding mitochondrial and ribosomal protein genes. Gene selection used training spots only. Over all sections, 126 distinct genes were analysed. The most frequent were \textit{MSMB}, \textit{TAGLN}, \textit{ACTG2}, \textit{ACTA2}, \textit{MYH11}, \textit{ACPP} and \textit{IGKC}, which mark prostatic epithelium, smooth muscle stroma and plasma cells.

\begin{figure}[t]
\centering
\includegraphics[width=0.75\textwidth]{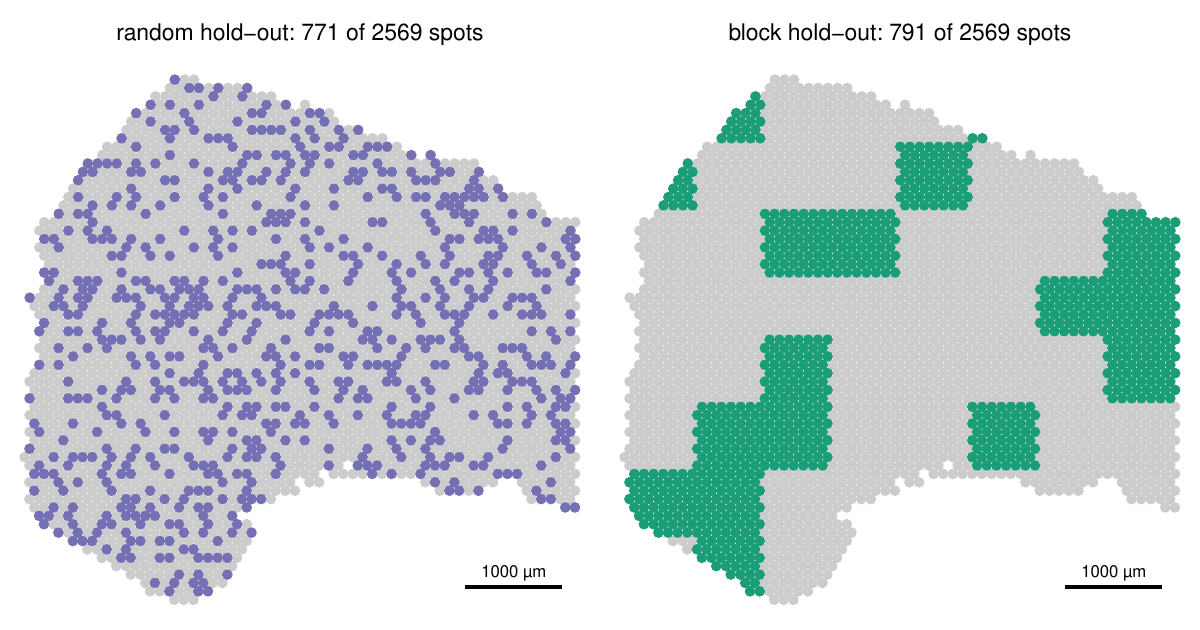}
\caption{Random and block hold-out designs on section MEND154.}
\label{fig:s1}
\end{figure}

Two designs were used for each section (Figure~\ref{fig:s1}). In the random design, 30\% of spots were held out at random, so most held-out spots have measured neighbours. In the block design, the section was divided into an $8\times8$ grid of tiles, and whole tiles were held out in random order until at least 30\% of spots were held out. This design mimics the loss of whole regions and is harder, because many held-out spots have no measured neighbours. Each section and design has its own fixed random seed, so the partition of a section does not depend on which other sections are analysed.

Genes within a section share the same spots, partition and tissue, so their scores are not independent. We therefore summarise each comparison by the mean difference over the 20 genes of each section and test whether these 22 section-level differences are centred at zero with the Wilcoxon signed rank test. We also report the share of the 440 section and gene pairs in which a model was strictly better; pairs in which the two models give the same value, which happens when $\hat\lambda\approx0$, count as not better.

\begin{figure}[p]
\centering
\includegraphics[width=\textwidth]{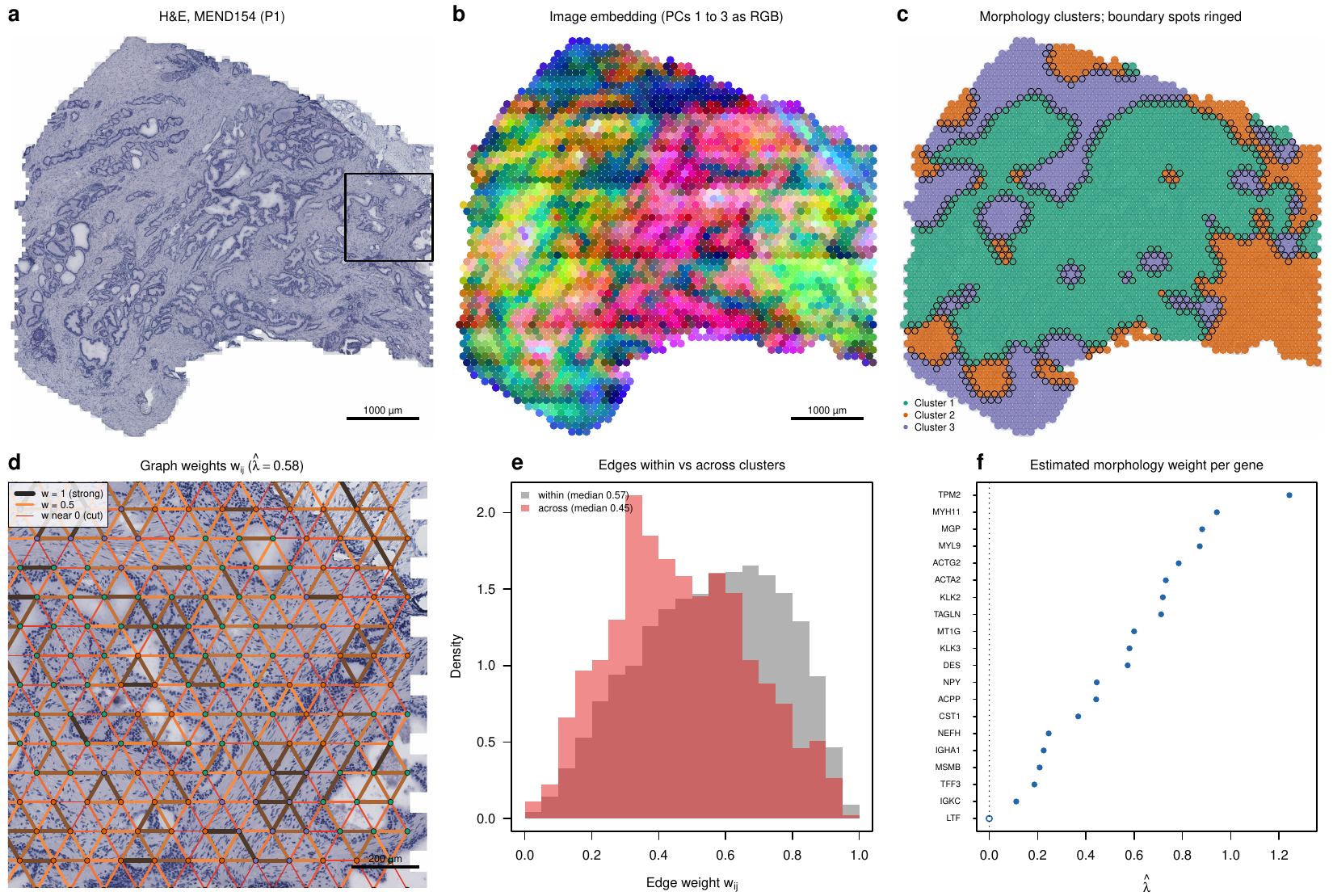}
\caption{MG-CAR-NB on section MEND154. (a) H\&E image. (b) Image embedding. (c) Morphology clusters and boundary spots. (d) Morphology-weighted graph in the boxed region of (a). (e) Edge weights within and across clusters. (f) Estimated $\lambda$ per gene.}
\label{fig:method}
\end{figure}

\begin{figure}[p]
\centering
\includegraphics[width=\textwidth,height=0.78\textheight,keepaspectratio]{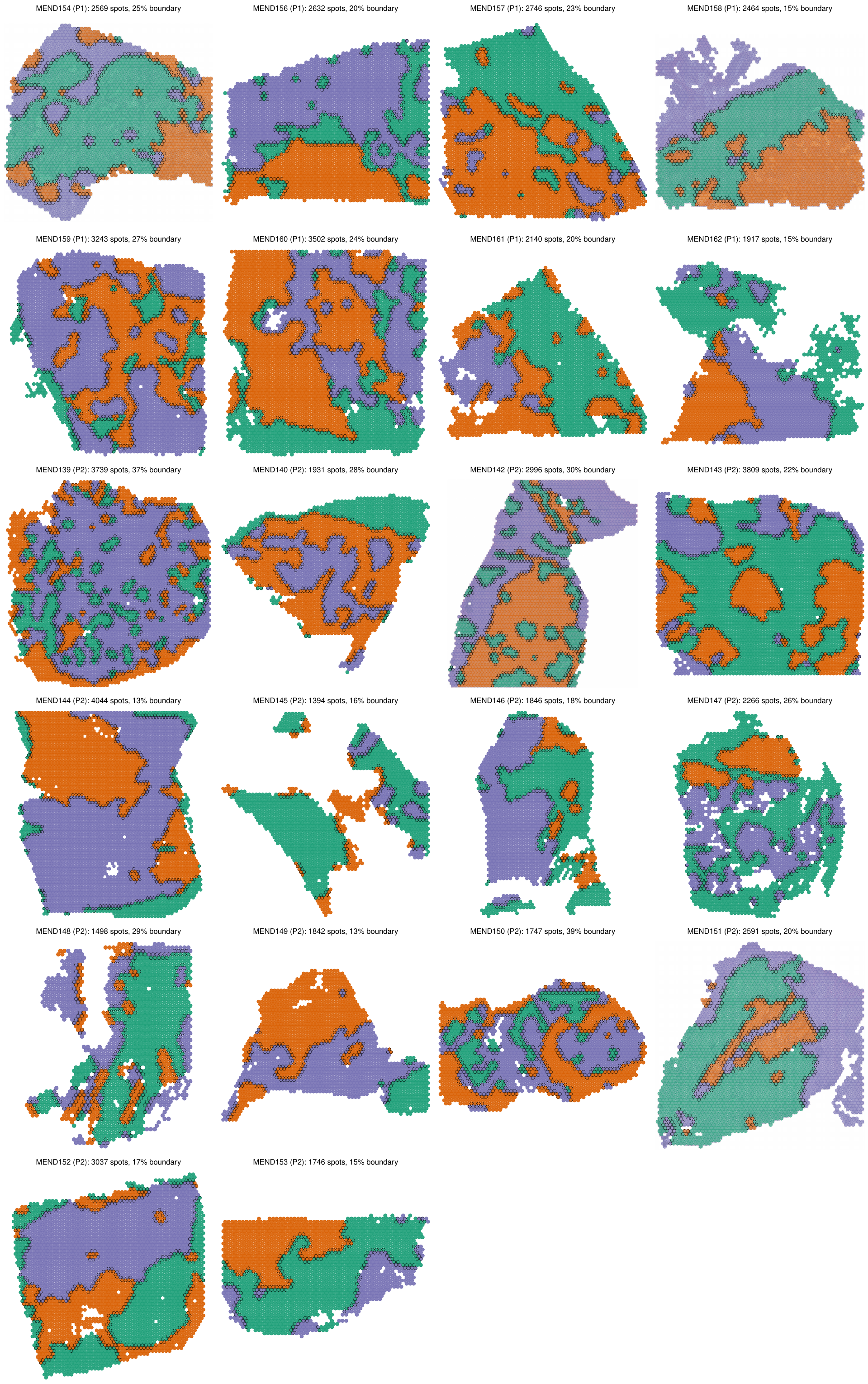}
\caption{Morphology clusters and boundary spots in all 22 sections.}
\label{fig:s2}
\end{figure}

Figure~\ref{fig:method} shows the method on section MEND154 of patient 1. The H\&E image (panel a), rebuilt by placing the HEST-1k patches at their spot positions, shows prostatic glands within a fibromuscular stroma. The first three principal components of the Phikon embedding, shown as red, green and blue (panel b), and the morphology clusters (panel c, boundary spots ringed) follow this structure. Across sections, 13\% to 39\% of spots were classed as boundary spots (median 21\%); Figure~\ref{fig:s2} shows the clusters of all sections. Panel d shows the graph in the boxed region of panel a, with weights computed at the median $\hat\lambda$ of the section; thick dark edges have weights near one and thin red edges have weights near zero. The weights are small on edges that cross from gland to stroma and around gland lumens, and large within each compartment. Over the whole section, edges across clusters had lower weights than edges within clusters (panel e). Panel f gives $\hat\lambda$ for each gene of this section in the random design, with open circles for $\hat\lambda\le0.01$.

\begin{figure}[t]
\centering
\includegraphics[width=\textwidth]{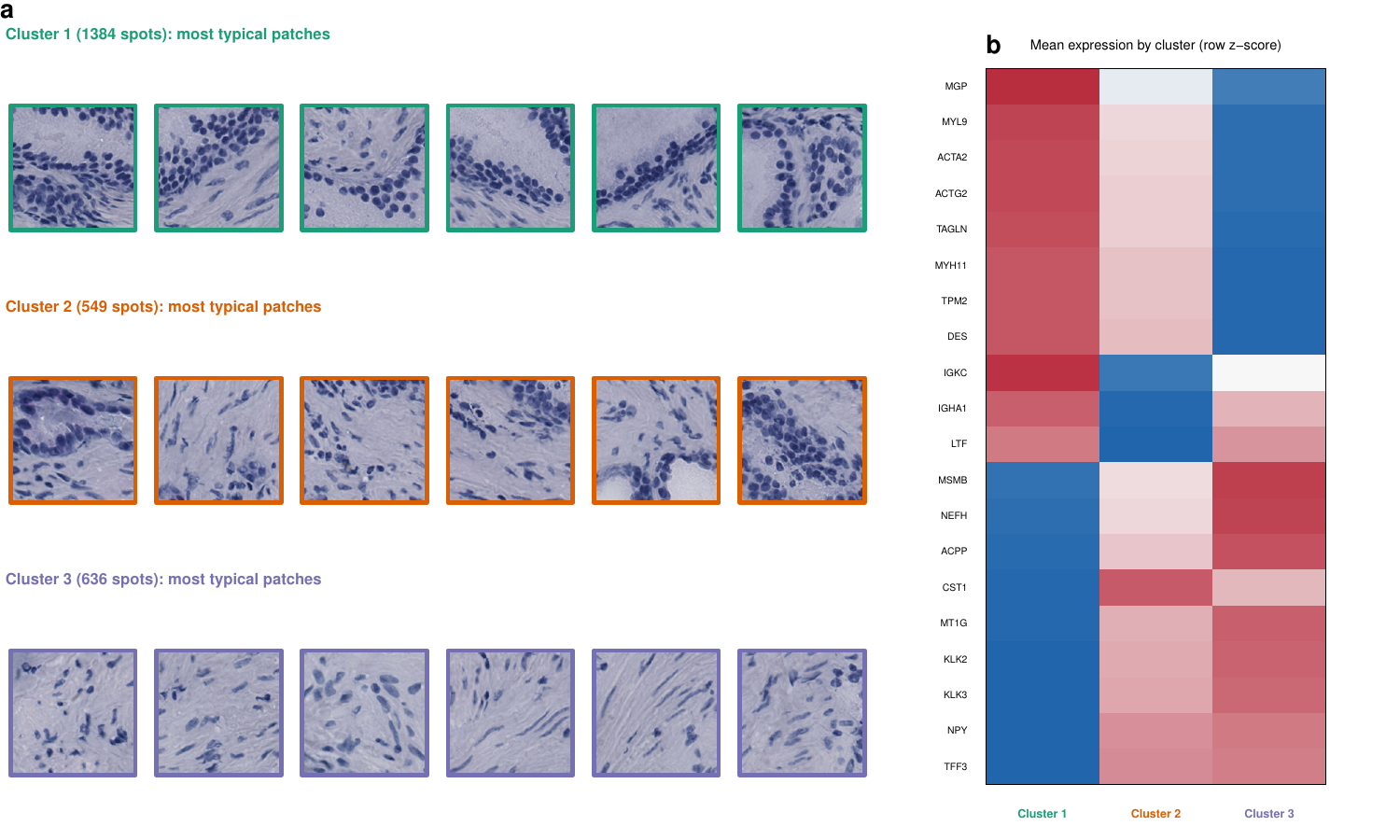}
\caption{Morphology clusters of section MEND154. (a) Typical patches of each cluster. (b) Mean expression of the modelled genes in each cluster.}
\label{fig:morph}
\end{figure}

Figure~\ref{fig:morph}a shows, for each morphology cluster, the six patches closest to the cluster centre in the embedding space, and Figure~\ref{fig:morph}b the mean $\log(1+\mathrm{CP10k})$ of the modelled genes in each cluster, standardised across clusters for each gene. The clusters match recognisable tissue types, and they differ in the expression of epithelial, stromal and immune genes.

\subsection{Prediction accuracy}

\begin{figure}[t]
\centering
\includegraphics[width=\textwidth]{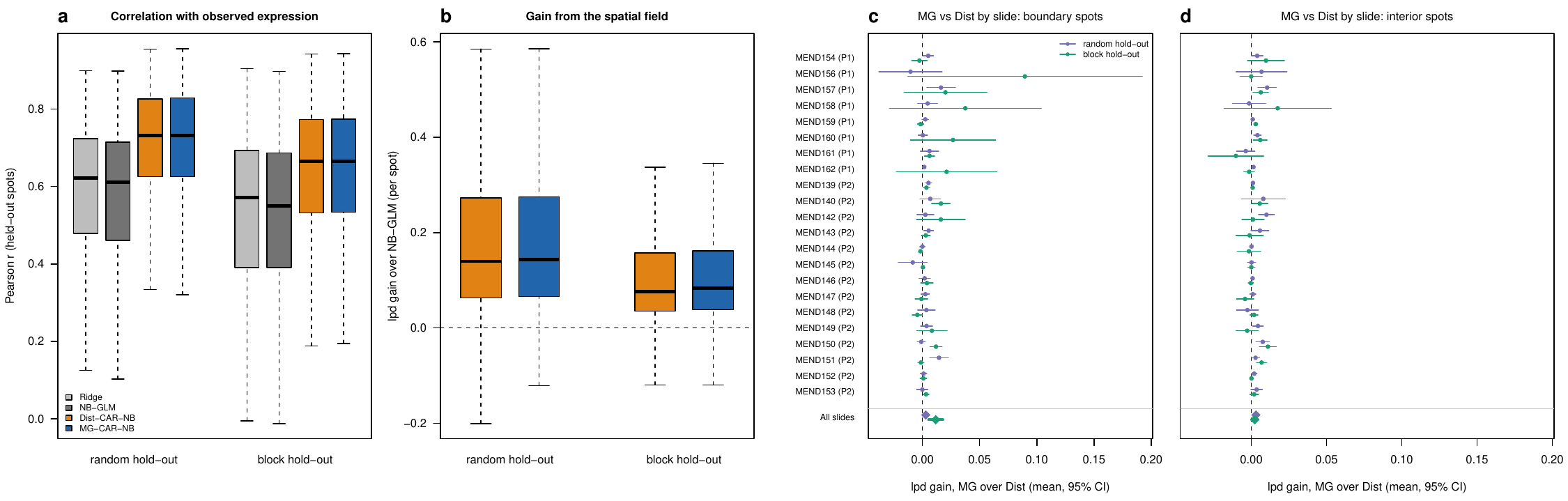}
\caption{Accuracy in 22 sections. (a) Pearson correlation by model. (b) Gain in lpd over NB-GLM. (c, d) Gain in lpd of MG-CAR-NB over Dist-CAR-NB per section at boundary (c) and interior (d) spots.}
\label{fig:acc}
\end{figure}

\begin{figure}[t]
\centering
\includegraphics[width=0.95\textwidth]{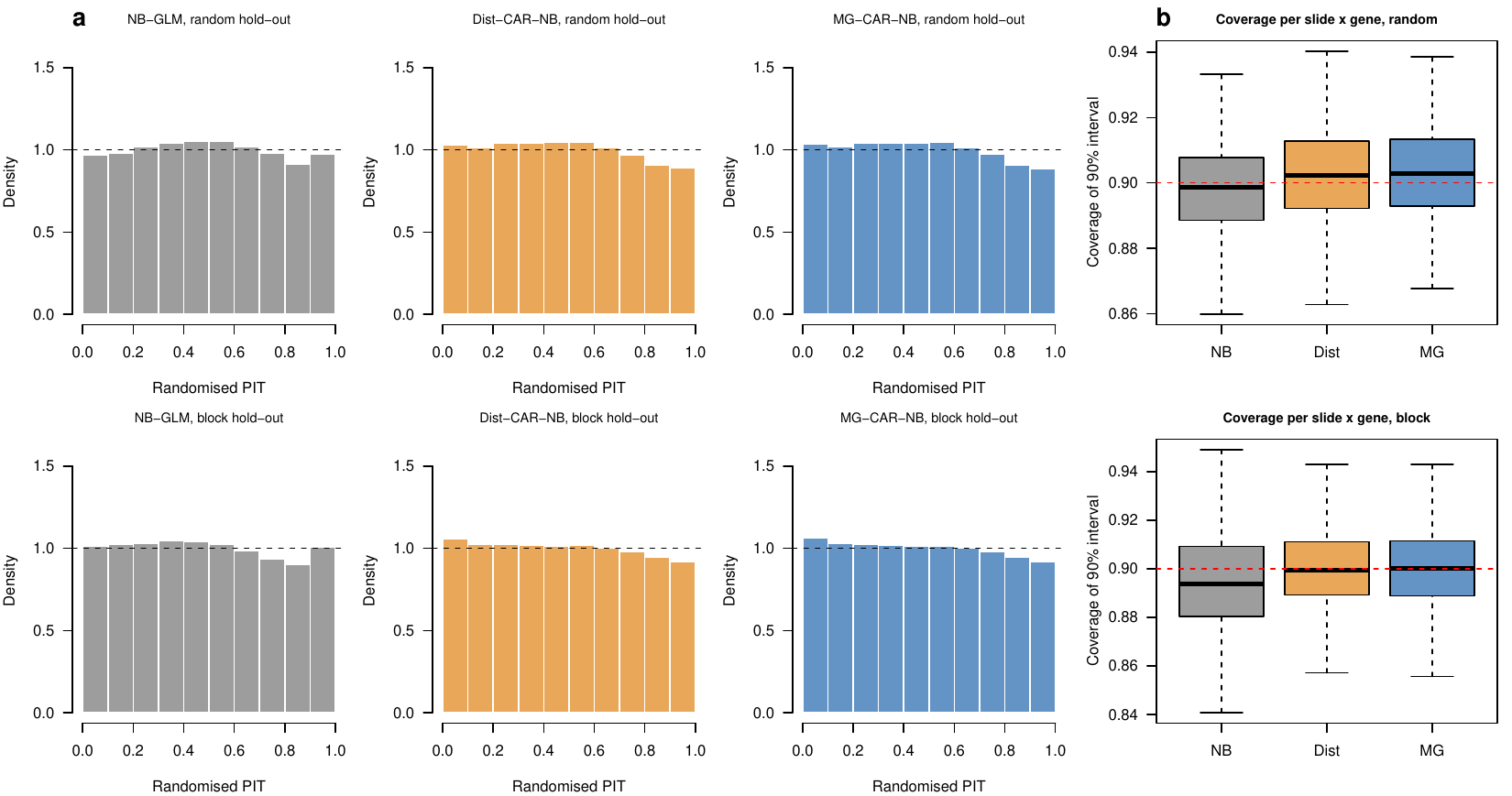}
\caption{Calibration in 22 sections. (a) Randomised PIT histograms. (b) Share of PIT values in $(0.05,0.95)$.}
\label{fig:calib}
\end{figure}

Table~\ref{tab:real_acc} gives the accuracy of the four models, averaged over the 440 section and gene pairs of each design; ridge regression gives point predictions only, so it has no lpd, PIT or interval width. The two spatial models were much more accurate than the image-only models. In the random design, the mean Pearson correlation rose from 0.584 for NB-GLM and 0.594 for ridge regression to 0.707 for Dist-CAR-NB and 0.708 for MG-CAR-NB; in the block design it rose from 0.530 and 0.540 to 0.637 and 0.638 (Figure~\ref{fig:acc}a,b). Compared with NB-GLM, Dist-CAR-NB improved the lpd for 99.5\% of section and gene pairs in the random design and 95.9\% in the block design, and its mean Pearson correlation was higher in all 22 sections in both designs (Wilcoxon $p<0.001$). The 90\% predictive intervals of the CAR models were also narrower (average width about 13.6 against 20.0 counts in the random design). All count models were well calibrated, with 89\% to 90\% of randomised PIT values in $(0.05,0.95)$ and close to flat PIT histograms (Figure~\ref{fig:calib}).

\begin{table}[t]
\centering
\caption{Accuracy at held-out spots in 22 prostate cancer sections. n.a.: not applicable.}
\label{tab:real_acc}
\small
\begin{tabular}{llrrrrr}
\toprule
Design & Model & Pearson $r$ & RMSE & lpd & PIT 90 & Width\\
\midrule
\multirow{4}{*}{Random}
 & Ridge       & 0.594 & 0.961 & n.a.      & n.a.  & n.a.\\
 & NB-GLM      & 0.584 & 1.077 & $-2.431$ & 0.898 & 20.04\\
 & Dist-CAR-NB & 0.707 & 0.872 & $-2.248$ & 0.902 & 13.63\\
 & MG-CAR-NB   & 0.708 & 0.871 & $-2.245$ & 0.903 & 13.55\\
\midrule
\multirow{4}{*}{Block}
 & Ridge       & 0.540 & 0.980 & n.a.      & n.a.  & n.a.\\
 & NB-GLM      & 0.530 & 1.101 & $-2.391$ & 0.892 & 19.34\\
 & Dist-CAR-NB & 0.637 & 0.920 & $-2.288$ & 0.898 & 16.37\\
 & MG-CAR-NB   & 0.638 & 0.920 & $-2.284$ & 0.898 & 16.20\\
\bottomrule
\end{tabular}
\end{table}

\subsection{Morphology weighting}

Table~\ref{tab:real_gain} compares MG-CAR-NB with Dist-CAR-NB. For each score it gives the mean gain per spot over all section and gene pairs, the share of pairs in which MG-CAR-NB was strictly better, the number of sections with a positive mean gain, and the $p$-value of the Wilcoxon signed rank test on the 22 section means; its last rows give the gain of Dist-CAR-NB over NB-GLM for comparison. In the random design, MG-CAR-NB improved the lpd in 18 of 22 sections (mean gain 0.0030 per spot; $p=0.0002$), and the Pearson correlation and RMSE in 18 of 22 sections ($p=0.0004$ and $p=0.002$). The gain was present at both boundary and interior spots. The gains were small in absolute terms, about 0.001 in Pearson correlation, but consistent across sections and in both patients (mean lpd gain 0.0029 in patient 1 and 0.0030 in patient 2). For genes with $\hat\lambda$ close to zero the two models give almost the same predictions, which partly explains why the share of section and gene pairs in which MG-CAR-NB was strictly better is lower than the share of sections.

In the block design, MG-CAR-NB improved the lpd in 17 of 22 sections ($p=0.006$), with a larger mean gain at boundary spots (0.0117; 16 of 22 sections, $p=0.002$) than at interior spots (0.0023; 14 of 22, $p=0.10$). The Pearson correlation also improved (18 of 22, $p=0.005$), but the RMSE did not (12 of 22, $p=0.77$). Figure~\ref{fig:acc}c,d shows the mean gain of each section with a 95\% confidence interval over genes, and the mean over all sections as a diamond. The boundary gains in the block design varied widely between sections, with large intervals for some sections of patient 1. Table~\ref{tab:s1} gives the size, number of edges, share of boundary spots in the random design and mean lpd gain of each section.

\begin{table}[t]
\centering
\caption{MG-CAR-NB compared with Dist-CAR-NB in 22 sections; positive gains favour MG-CAR-NB.}
\label{tab:real_gain}
\small
\begin{tabular}{llrrrr}
\toprule
Design & Score & Gain & Genes better & Sections better & $p$\\
\midrule
\multirow{7}{*}{Random}
 & lpd, all spots      & 0.0030 & 68.0\% & 18/22 & 0.0002\\
 & lpd, boundary       & 0.0029 & 57.0\% & 18/22 & 0.007\\
 & lpd, interior       & 0.0031 & 64.5\% & 19/22 & 0.001\\
 & Pearson $r$         & 0.0008 & 59.3\% & 18/22 & 0.0004\\
 & RMSE, all spots     & 0.0010 & 58.9\% & 18/22 & 0.002\\
 & RMSE, boundary      & 0.0015 & 54.8\% & 16/22 & 0.002\\
 & RMSE, interior      & 0.0008 & 54.3\% & 16/22 & 0.009\\
\midrule
\multirow{7}{*}{Block}
 & lpd, all spots      & 0.0041 & 59.1\% & 17/22 & 0.006\\
 & lpd, boundary       & 0.0117 & 56.4\% & 16/22 & 0.002\\
 & lpd, interior       & 0.0023 & 58.6\% & 14/22 & 0.10\\
 & Pearson $r$         & 0.0008 & 56.1\% & 18/22 & 0.005\\
 & RMSE, all spots     & 0.0000 & 45.5\% & 12/22 & 0.77\\
 & RMSE, boundary      & 0.0004 & 52.0\% & 11/22 & 0.75\\
 & RMSE, interior      & $-0.0001$ & 44.5\% & 13/22 & 0.77\\
\midrule
\multicolumn{6}{l}{\textit{Dist-CAR-NB compared with NB-GLM}}\\
Random & lpd / Pearson $r$ & 0.183 / 0.123 & 99.5\% / 98.4\% & 22/22 & $<0.001$\\
Block  & lpd / Pearson $r$ & 0.103 / 0.107 & 95.9\% / 96.6\% & 20/22 / 22/22 & $<0.001$\\
\bottomrule
\end{tabular}
\end{table}

\begin{table}[t]
\centering
\caption{Sections analysed and mean lpd gain of MG-CAR-NB over Dist-CAR-NB.}
\label{tab:s1}
\small
\begin{tabular}{llrrrrr}
\toprule
Section & Patient & Spots & Edges & Boundary & \multicolumn{2}{c}{lpd gain}\\
\cmidrule(lr){6-7}
 & & & & & Random & Block\\
\midrule
MEND154 & 1 & 2569 & 7477 & 24.5\% & 0.0042 & 0.0065\\
MEND156 & 1 & 2632 & 7654 & 20.4\% & 0.0032 & 0.0162\\
MEND157 & 1 & 2746 & 8004 & 23.5\% & 0.0118 & 0.0093\\
MEND158 & 1 & 2464 & 7057 & 14.6\% & $-0.0006$ & 0.0205\\
MEND159 & 1 & 3243 & 9424 & 27.0\% & 0.0014 & 0.0018\\
MEND160 & 1 & 3502 & 10162 & 23.7\% & 0.0032 & 0.0116\\
MEND161 & 1 & 2140 & 6109 & 19.9\% & $-0.0018$ & $-0.0080$\\
MEND162 & 1 & 1917 & 5274 & 15.3\% & 0.0015 & 0.0024\\
MEND139 & 2 & 3739 & 10902 & 37.2\% & 0.0026 & 0.0016\\
MEND140 & 2 & 1931 & 5552 & 27.7\% & 0.0077 & 0.0082\\
MEND142 & 2 & 2996 & 8711 & 30.1\% & 0.0078 & 0.0051\\
MEND143 & 2 & 3809 & 11153 & 22.0\% & 0.0057 & $-0.0002$\\
MEND144 & 2 & 4044 & 11763 & 12.9\% & 0.0001 & $-0.0016$\\
MEND145 & 2 & 1394 & 3792 & 16.1\% & $-0.0014$ & 0.0001\\
MEND146 & 2 & 1846 & 5204 & 18.1\% & 0.0011 & 0.0006\\
MEND147 & 2 & 2266 & 6262 & 26.3\% & 0.0015 & $-0.0034$\\
MEND148 & 2 & 1498 & 4080 & 29.0\% & $-0.0006$ & 0.0002\\
MEND149 & 2 & 1842 & 5234 & 13.2\% & 0.0043 & $-0.0010$\\
MEND150 & 2 & 1747 & 5000 & 39.2\% & 0.0038 & 0.0113\\
MEND151 & 2 & 2591 & 7441 & 20.0\% & 0.0051 & 0.0052\\
MEND152 & 2 & 3037 & 8784 & 17.1\% & 0.0018 & 0.0002\\
MEND153 & 2 & 1746 & 4992 & 14.9\% & 0.0031 & 0.0026\\
\bottomrule
\end{tabular}
\end{table}

\begin{figure}[p]
\centering
\includegraphics[width=\textwidth]{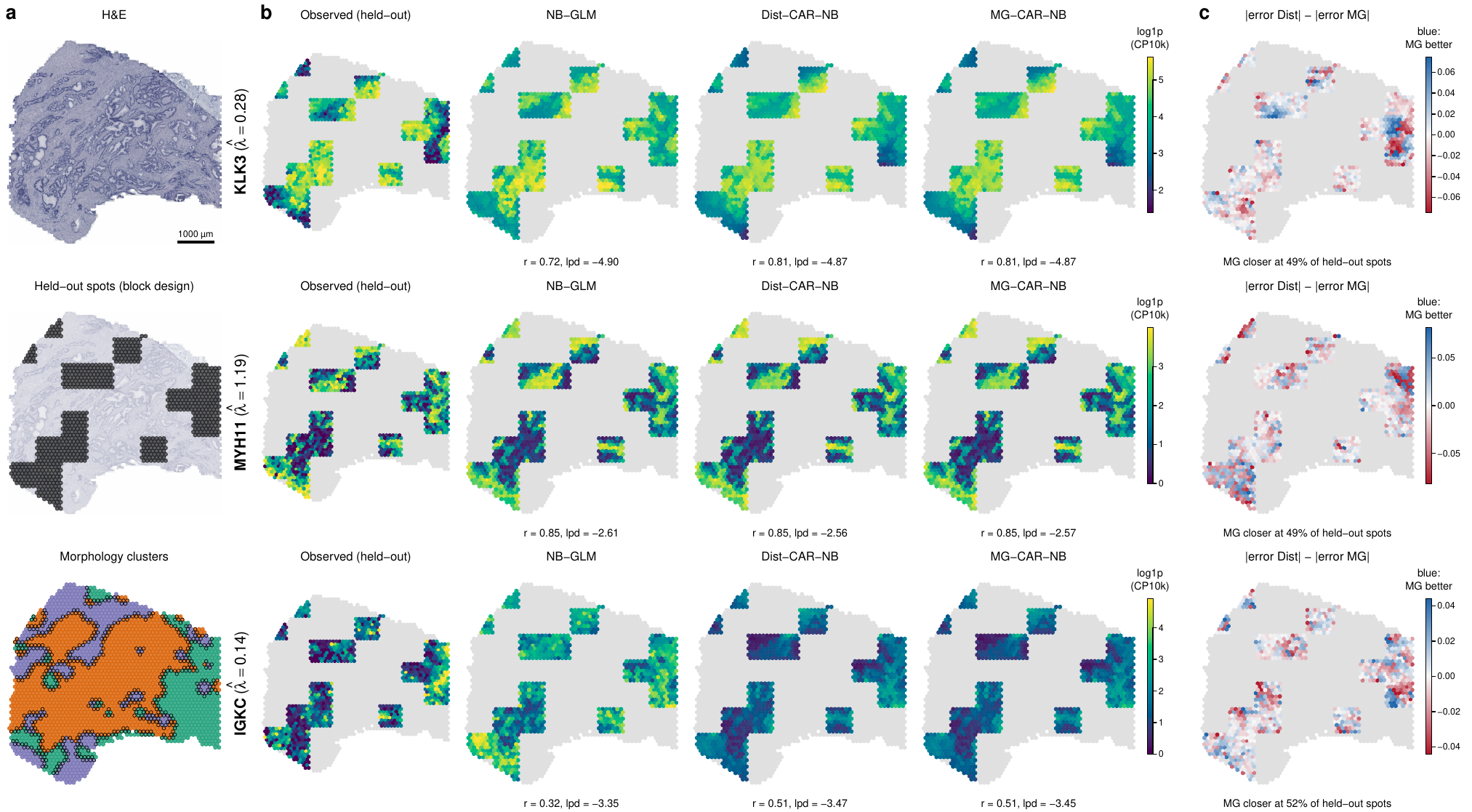}
\caption{Predictions for three genes in the block design of section MEND154. (a) H\&E image, held-out spots and morphology clusters. (b) Observed and predicted expression at held-out spots. (c) Spots where MG-CAR-NB (blue) or Dist-CAR-NB (red) is closer to the observed value.}
\label{fig:maps}
\end{figure}

Figure~\ref{fig:maps} shows predictions in the block design of MEND154 for an epithelial gene (\textit{KLK3}), a smooth muscle gene (\textit{MYH11}) and an immunoglobulin gene (\textit{IGKC}), on the $\log(1+\mathrm{CP10k})$ scale, with training spots in grey and the Pearson correlation and lpd of each model under its panel. Both spatial models recover the large-scale pattern of each gene inside the held-out tiles much better than NB-GLM, and the differences between the two spatial models are small and spread over the held-out region.

\subsection{Which genes follow tissue borders}

\begin{figure}[t]
\centering
\includegraphics[width=\textwidth]{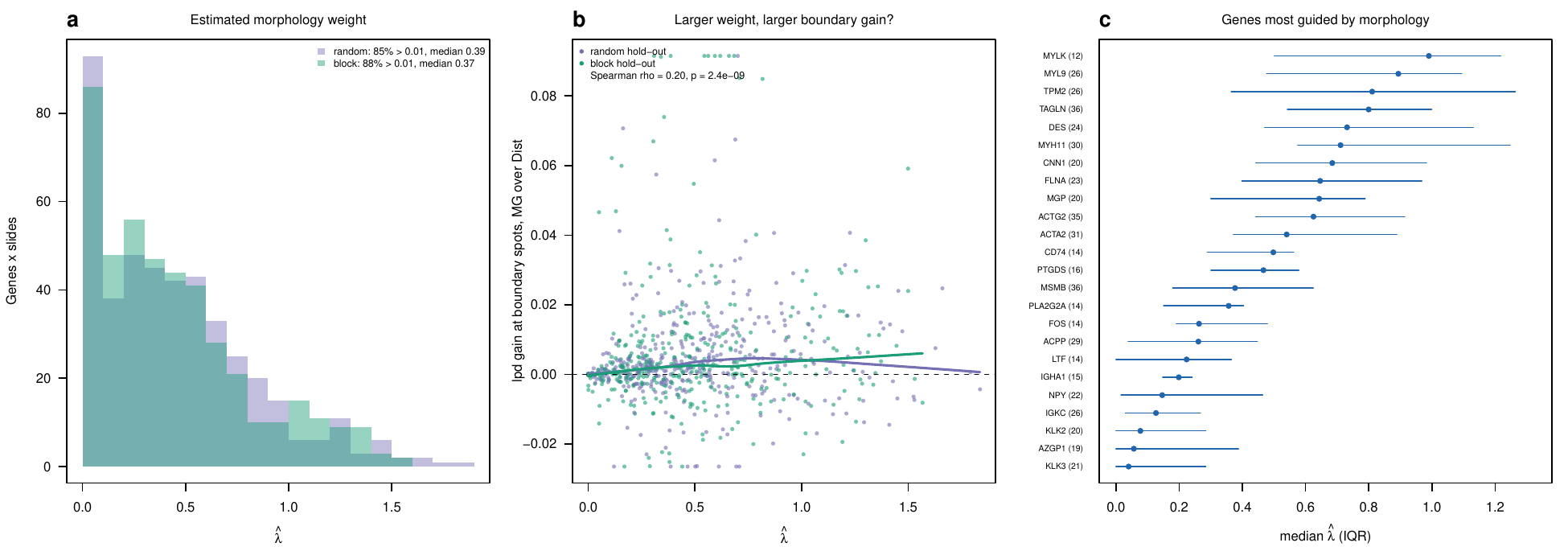}
\caption{Estimated morphology weight $\hat\lambda$ in 22 sections. (a) Distribution by design. (b) Relation to the lpd gain at boundary spots. (c) Genes with the largest median $\hat\lambda$.}
\label{fig:lambda}
\end{figure}

The estimated morphology weight was above 0.01 for 85\% of section and gene pairs in the random design and 88\% in the block design, with median 0.39 and 0.37 (Figure~\ref{fig:lambda}a). It varied between genes in a consistent way across sections. Figure~\ref{fig:lambda}c gives the median and interquartile range of $\hat\lambda$ for the 25 genes with the largest median among those analysed in at least 11 section and design pairs, with the number of pairs in parentheses. The largest values were found for genes of smooth muscle and fibromuscular stroma: \textit{MYLK} (median $\hat\lambda=0.99$), \textit{MYL9} (0.89), \textit{TPM2} (0.81), \textit{TAGLN} (0.80), \textit{DES} (0.73), \textit{MYH11} (0.71), \textit{CNN1} (0.68) and \textit{FLNA} (0.65). In the prostate, the fibromuscular stroma surrounds the glands and is clearly separated from them in H\&E images, so a sharp change in these genes at the border is expected. The smallest values were found for secretory epithelial genes such as \textit{KLK3}, \textit{AZGP1} and \textit{KLK2} and for immunoglobulin genes. Across all section and gene pairs, larger $\hat\lambda$ went with larger lpd gains at boundary spots (Spearman correlation 0.20; Figure~\ref{fig:lambda}b, with lowess curves), although this correlation is computed on pairs that are not independent.

Genes also differed in the estimated dispersion. The dispersion parameter reached its upper bound of 1000 in 13\% of Dist-CAR-NB fits and 16\% of MG-CAR-NB fits, almost always for highly expressed secretory epithelial genes (\textit{ACPP}, \textit{KLK3}, \textit{AZGP1}, \textit{KLK2}, \textit{MSMB}). For these genes, the spatial random effect accounts for nearly all of the extra variation, and the count distribution given $\bphi$ is close to Poisson. This agrees with the simulation, in which the CAR models overestimated $\theta$.

\subsection{Sensitivity to image features}\label{sec:sens}

In a pilot analysis of four sections (MEND142, MEND151, MEND154 and MEND158), we compared Phikon embeddings with 17 handcrafted features of colour, stain intensity from colour deconvolution \citep{ruifrok2001} and texture. With handcrafted features, the median $\hat\lambda$ was 0.04 and MG-CAR-NB and Dist-CAR-NB had the same mean Pearson correlation in the random design (0.741 for both). With Phikon embeddings on the same sections, the median $\hat\lambda$ was 0.58 and MG-CAR-NB was better than Dist-CAR-NB for 71\% of genes in the random design. As in the simulation, the benefit of morphology weighting depends on how much the image features know about tissue compartments.

%% ============================================================================
\FloatBarrier
\section{Discussion}\label{sec:disc}

We proposed MG-CAR-NB, a negative binomial model with a CAR random effect whose neighbourhood weights are set by the similarity of histology between neighbouring spots. The model has a small number of interpretable parameters, contains the distance-only CAR model as the special case $\lambda=0$, and gives calibrated predictive distributions for counts at unmeasured spots.

Most of the gain over image-only prediction came from the spatial random effect itself. In the prostate sections, the spatial models raised the mean Pearson correlation from at most 0.59 to 0.71 in the random design and narrowed the predictive intervals, while staying calibrated. Ridge regression on foundation model embeddings, a standard benchmark for this task \citep{jaume2024}, was less accurate when measured spots were available in the same section. Morphology weighting gave a further gain that was small but reproducible across sections when held-out spots had measured neighbours. Its size in the real data (about 0.001 in Pearson correlation and 0.003 nats per spot in lpd) is much smaller than in the simulation. In the simulation the compartment effect was large, sharp and fully visible in the features. In real tissue many borders are gradual, Visium spots mix cell types, and only part of the expression change at a border is captured by eight principal components of an embedding. The estimated weight also had a clear biological reading. It was largest for smooth muscle and stromal genes and smallest for secretory epithelial and immunoglobulin genes, which gives a gene-level measure of how closely spatial variation follows visible tissue structure. Neither image-only models nor distance-only spatial models provide such a measure.

The block design results are less clear. When whole regions are held out, many test spots have no measured neighbour, and their predictions depend on the covariates and on the conditional mean carried through the graph from distant observed spots. The weights then change which observed spots inform a test spot, but the information is weak. In our analysis the block design showed gains in lpd and correlation, but not in RMSE, and the gains varied widely between sections. The evidence that morphology weighting helps to fill in whole missing regions is therefore weak.

The likelihood ratio test for $\lambda=0$ has a valid boundary reference distribution when the CAR model is correct, as the bootstrap showed, but it rejects too often when the true field is not a CAR field, which is the usual situation in real tissue. We therefore recommend predictive scores rather than this test to decide whether morphology weighting is useful. The dispersion parameter was overestimated under misspecification and often reached its bound for highly expressed epithelial genes. This does not harm calibration, which was good in all analyses, but $\hat\theta$ should not be interpreted as the biological overdispersion of a gene.

This study has several limitations. The real data come from one cohort, one platform and two patients, so the results may not hold for other tissues or for higher resolution platforms. Each section and design used one random partition, and the block design results may depend on it; repeated partitions would give more stable estimates. Boundary spots in the real data were defined from image clusters, which only approximate the true tissue compartments. Hyperparameters were estimated by maximising the approximate marginal likelihood, so their uncertainty is not carried into the predictions, and the Laplace approximation may be less accurate for genes with very low counts. We used 20 highly variable genes per section and one foundation model, Phikon.

The model can be extended in several ways. A shared $\lambda$ across genes, which gave similar accuracy in the simulation, or a hierarchical prior over genes would pool information across genes. A full Bayesian treatment of the hyperparameters, for example with integrated nested Laplace approximations \citep{rue2009}, would propagate their uncertainty. Larger pathology foundation models, such as UNI \citep{chen2024}, may describe tissue compartments better, which the simulation and the pilot comparison suggest would increase the benefit of morphology weighting. Applying the model to platforms with smaller spots, where tissue borders are sharper relative to the spot size, would require faster approximations for the scaling constant and for the sparse factorisations, but it may also be the setting in which morphology-guided smoothing is most useful.

MG-CAR-NB gives accurate and calibrated predictions of spot-level counts from histology and measured neighbouring spots, and its morphology weight shows which genes follow visible tissue borders. Because the distance-only model is a special case, morphology weighting can be added at little risk, and its benefit is expected to grow as image features improve.

%% ============================================================================
\section*{Data availability}
The HEST-1k data are publicly available from Hugging Face (\url{https://huggingface.co/datasets/MahmoodLab/hest}). The 22 sections analysed, from the prostate cancer study of \citet{erickson2022}, are MEND139, MEND140 and MEND142 to MEND162, excluding MEND155. The Phikon model weights are available from Hugging Face (\url{https://huggingface.co/owkin/phikon}).

\section*{Ethics approval}
This study is a secondary analysis of publicly available, de-identified data. No new data were collected from human participants. Ethical approval for the original data collection was obtained by the original investigators, as reported by \citet{erickson2022}. No further ethical approval was required for this analysis.

\section*{Competing interests}
The author declares no competing interests.

\bibliographystyle{plainnat}
\bibliography{refs}

\end{document}